\documentclass[%
 reprint,
 superscriptaddress,
 amsmath,amssymb,
 aps,
 pra,
]{revtex4-2}

\usepackage{graphicx}% Include figure files
\usepackage{dcolumn}% Align table columns on decimal point
\usepackage{bm}% bold math
\usepackage[colorlinks=true, allcolors=blue]{hyperref}% add hypertext capabilities
\begin{document}

\preprint{APS/123-QED}

\title{Realization of Discrete-Time Quantum Walks via Dynamic Circuits}

\author{Wei-Ting Wang}
 \email{aroe01325@gmail.com}
 \affiliation{Department of Physics, National Taiwan University, Taipei 106319, Taiwan}

\author{Ching-Ray Chang}
 \email{crchang@phys.ntu.edu.tw}
 \affiliation{Department of Physics, National Taiwan University, Taipei 106319, Taiwan}
 \affiliation{Department of Physics and Quantum Information Center, Chung Yuan Christian University, Taoyuan 320314, Taiwan}

\date{\today}% It is always \today, today,

\begin{abstract}
\label{abstract}
Discrete-time quantum walks (DTQWs) are fundamental models of quantum dynamics with applications in various areas of quantum information science. However, their implementation on quantum hardware can require deep circuits, making circuit-depth reduction an important challenge. Recently, dynamic circuits have emerged as a promising approach to reducing coherent gate requirements through mid-circuit measurements and classical feed-forward operations. In this work, we investigate the use of dynamic circuits to optimize DTQW implementations. By formulating the time evolution in the momentum representation of an $n$-qubit position register, we implement the conditional shift operations using measurement-based fan-out gates, reducing the CNOT depth per evolution step to $O(1)$ on hardware with 1D line connectivity. The walker's state is subsequently transformed back to the position representation using a semiclassical quantum Fourier transform (SQFT), which replaces coherent two-qubit gates with $O(n)$ mid-circuit measurements and classical feed-forward operations. We experimentally compare unitary, dynamic, and hybrid architectures on an IBM Quantum Heron processor, demonstrating their respective resource and noise trade-offs. Our results show that dynamic circuits can improve spatial scalability, while the hybrid architecture better preserves fidelity over multi-step evolution on current quantum hardware.

\end{abstract}

\maketitle

%\tableofcontents

\section{\label{Sec: Introduction}Introduction}

Quantum walks (QWs) serve as a fundamental computational primitive in quantum information science, where quantum superposition and interference give rise to dynamics that differ significantly from classical random walks. Owing to these properties, QWs have been widely applied in developing advanced quantum algorithms, including quantum search~\cite{childs2004spatial,portugal2013quantum,apers2022quadratic,peng2024deterministic}, topology analysis~\cite{douglas2008classical,berry2011two}, quantum dynamic simulation~\cite{strauch2006relativistic,bracken2007free,kurzynski2008relativistic,fillion2017algorithm,schreiber2011decoherence,derevyanko2018anderson,kitagawa2010exploring,di2016quantum}, and quantum machine learning~\cite{dernbach2019quantum,rajauria2020estimation,chang2024novel}. Among the various formulations, the Discrete-Time Quantum Walk (DTQW)~\cite{aharonov1993quantum, tregenna2003controlling} governs the evolution of a walker's position in a discrete space based on the state of an auxiliary coin system. 

Beyond their applications in quantum simulation and quantum algorithms, DTQWs also provide a versatile framework for exploring quantum-information properties. These include coin-position entanglement characterized by the von Neumann entropy \cite{ide2010entanglement,orthey2019connecting,mallick2016dirac}, quantum magic quantified by the Stabilizer Rényi Entropy (SRE) \cite{mittal2026quantum}, and quantum metrology characterized by the quantum Fisher information (QFI) \cite{annabestani2022multiparameter,cavazzoni2024coin}. Furthermore, information scrambling in DTQWs has been investigated through out-of-time-ordered correlators and Krylov complexity \cite{sahu2024information}, highlighting their potential for exploring quantum correlations, quantum resources, and information dynamics.

However, executing DTQWs on near-term quantum hardware~\cite{preskill2018quantum} remains a significant challenge. In the standard position representation, the operations for walker translation rely on multi-controlled qubit gates~\cite{fillion2017algorithm,douglas2009efficient}, which are severely hindered by hardware limitations such as restricted qubit connectivity and coherent gate errors. Moreover, reducing gate complexity and circuit depth is essential for accelerating algorithm execution, even on future fault-tolerant quantum computers. 

To overcome these constraints, through an appropriate position-to-qubit mapping~\cite{singh2021quantum}, DTQWs have been realized on NISQ devices~\cite{huerta2020quantum,wang2024observing}, though such implementations remain restricted to a small number of steps and limited position space sizes. Alternatively, reformulating the DTQW in the momentum representation relaxes qubit connectivity requirements and reduces gate complexity during the walk evolution~\cite{shakeel2020efficient,razzoli2024efficient}. While this simplifies the time-evolution steps, it transfers the circuit complexity to the terminal readout stage, as mapping the momentum state back to the position representation requires a Quantum Fourier Transform (QFT). The standard unitary QFT inherently requires all-to-all connectivity and scales as $O(n^2)$ two-qubit gates for an $n$-qubit position space. The efficiency of this momentum-space approach also depends on the preparation of the initial state. In particular, it is most advantageous when the initial state can be efficiently prepared directly in the momentum basis. For general initial states specified in the position basis, such a preparation may introduce additional circuit overhead.

Recently, dynamic circuits (DCs), which incorporate mid-circuit measurements (MCMs) and classical feed-forward (FF) operations, have emerged as a promising approach to reducing circuit depth in tasks such as quantum state preparation~\cite{malz2024preparation,smith2024constant,zhang2024characterizing} and long-range entanglement generation~\cite{baumer2024efficient,kang2025entanglement,baumer2025quantum}. Another important application is the semiclassical quantum Fourier transform (SQFT), which replaces a QFT followed by measurement (QFT+M) with a sequence of single-qubit measurements and classically conditioned single-qubit phase gates, thereby avoiding the need for coherent two-qubit gates and their associated connectivity requirements~\cite{griffiths1996semiclassical,baumer2024quantum}. These developments demonstrate the potential of measurement-based architectures to alleviate connectivity constraints and improve the scalability of quantum circuit implementations.

Although measurement-based fan-out gate~\cite{baumer2025quantum} and SQFT have been studied as individual DC primitives, their integration into DTQW circuits introduces distinct resource and noise trade-offs that remain to be investigated. In this work, we explore these trade-offs by developing and comparing three DTQW implementations: unitary, dynamic, and hybrid architectures. Using an IBM quantum processor~\cite{IBMQuantum}, we benchmark their resource requirements as the position size increases and evaluate their performance over multiple evolution steps. In particular, we investigate whether the reduction in coherent two-qubit gate depth offered by measurement-based operations translates into practical advantages on current quantum hardware, taking into account the additional overhead and noise associated with MCM and FF operations.

The remainder of this paper is organized as follows. Section~\ref{Sec: Theory} introduces the theoretical framework of the DTQW, deriving its matrix formulation in the momentum representation. In Sec.~\ref{Sec: Implementation}, we detail unitary, dynamic, and hybrid circuit architectures for the DTQW. Section~\ref{Sec: Results} presents our experimental implementations, evaluating the trade-offs between circuit depth and hardware noise. We first evaluate the position scalability for single-step. Subsequently, we validate muli-step time evolution. Finally, Sec.~\ref{Sec: Conclusions} summarizes our findings and outlines future perspectives for implementation DTQWs via DC.

\section{\label{Sec: Theory}THEORETICAL FRAMEWORK}

\subsection{\label{Sec: DTQW}Discrete-Time Quantum Walk}

In a DTQW, the system is described by a composite Hilbert space $\mathcal{H} = \mathcal{H}_c \otimes \mathcal{H}_p$. The walker moves along a discrete position space $\mathcal{H}_p$ spanned by the basis states $|x\rangle_p$ with $x \in \mathbb{Z}$, while the direction of movement is governed by a two-component coin space $\mathcal{H}_c$ spanned by $\{|0\rangle_c, |1\rangle_c\}$. The single-step walk operator of the DTQW is defined as:
\begin{equation}
    U_{\text{DTQW}} = S(C(\theta) \otimes I_p),
\label{eq: DTQW_matrix}
\end{equation}
where $C(\theta)$ is the coin operator, $S$ is the conditional shift operator, and $I_p$ is the identity operator acting on the position space.

The coin operator $C(\theta)$ is typically implemented as a single-qubit rotation acting only on $\mathcal{H}_c$ with a rotation angle $\theta$. The conditional shift operator $S$ couples the coin and position spaces, moving the walker based on the state of the coin. This operator shifts the particle to the left if the coin state is $|0\rangle_c$ and to the right if the coin state is $|1\rangle_c$:
\begin{equation}
\begin{aligned}
    S &= |0\rangle\langle0|_c \otimes T_{-} + |1\rangle\langle1|_c \otimes T_{+} \\
      &= S_{+}S_{-} \\
      &= \begin{pmatrix} T_- & 0 \\ 0 & T_+ \end{pmatrix},
\end{aligned}
\label{eq: conditional shift operators}
\end{equation}
where
\begin{align}
    S_{+} &= |0\rangle\langle0|_c \otimes I_{p} + |1\rangle\langle1|_c \otimes T_{+}, \\
    S_{-} &= |0\rangle\langle0|_c \otimes T_{-} + |1\rangle\langle1|_c \otimes I_{p},
\end{align}
are the conditional right-shift and left-shift operators, respectively. Here, the translation operators are defined as
\begin{equation}
    T_{\pm} = \sum_x |x \pm 1\rangle\langle x|.
\label{eq: translation operators}
\end{equation}

At any given discrete time step $t$, the state of the quantum walker, $|\Psi(t)\rangle$, is obtained by applying the walk operator iteratively to the initial state $|\Psi(0)\rangle$:
\begin{equation}
    |\Psi(t)\rangle = (U_{\text{DTQW}})^t |\Psi(0)\rangle.
\end{equation}
This state can be expressed as a superposition over all possible positions and coin states:
\begin{equation}
    |\Psi(t)\rangle = \sum_{x \in \mathbb{Z}} \left( \psi_{L}(x,t)|0\rangle_c + \psi_{R}(x,t)|1\rangle_c \right) \otimes |x\rangle,
\end{equation}
where $\psi_{L}(x,t)$ and $\psi_{R}(x,t)$ are the complex probability amplitudes associated with the left- and right-moving components at position $x$, respectively. The probability $P(x,t)$ of finding the particle at position $x$ and time $t$ is given by the sum of the squared magnitudes of the probability amplitudes:
\begin{equation}
P(x,t) = |\psi_{L}(x,t)|^2 + |\psi_{R}(x,t)|^2.
\end{equation}

\begin{figure}[t]
\includegraphics[width=\linewidth]{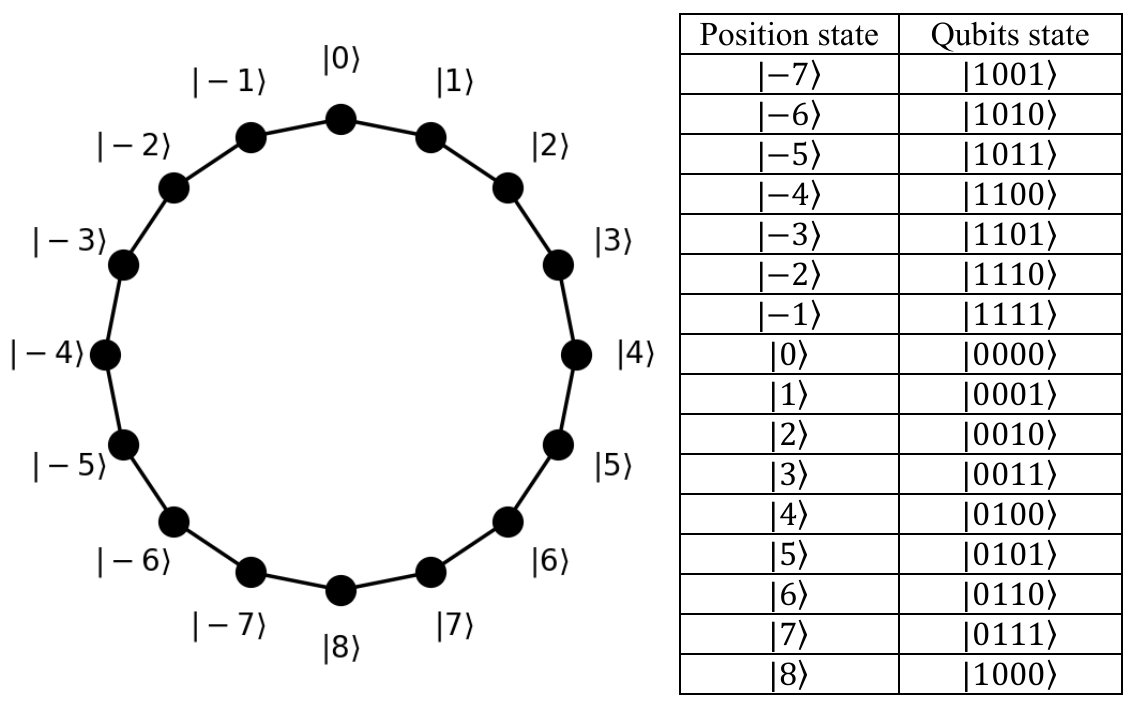}
\caption{Position mapping of qubit states to position states via binary encoding}
\label{fig: position_mapping} 
\end{figure}

\begin{figure*}[ht]
\centering
\includegraphics[width=\linewidth]{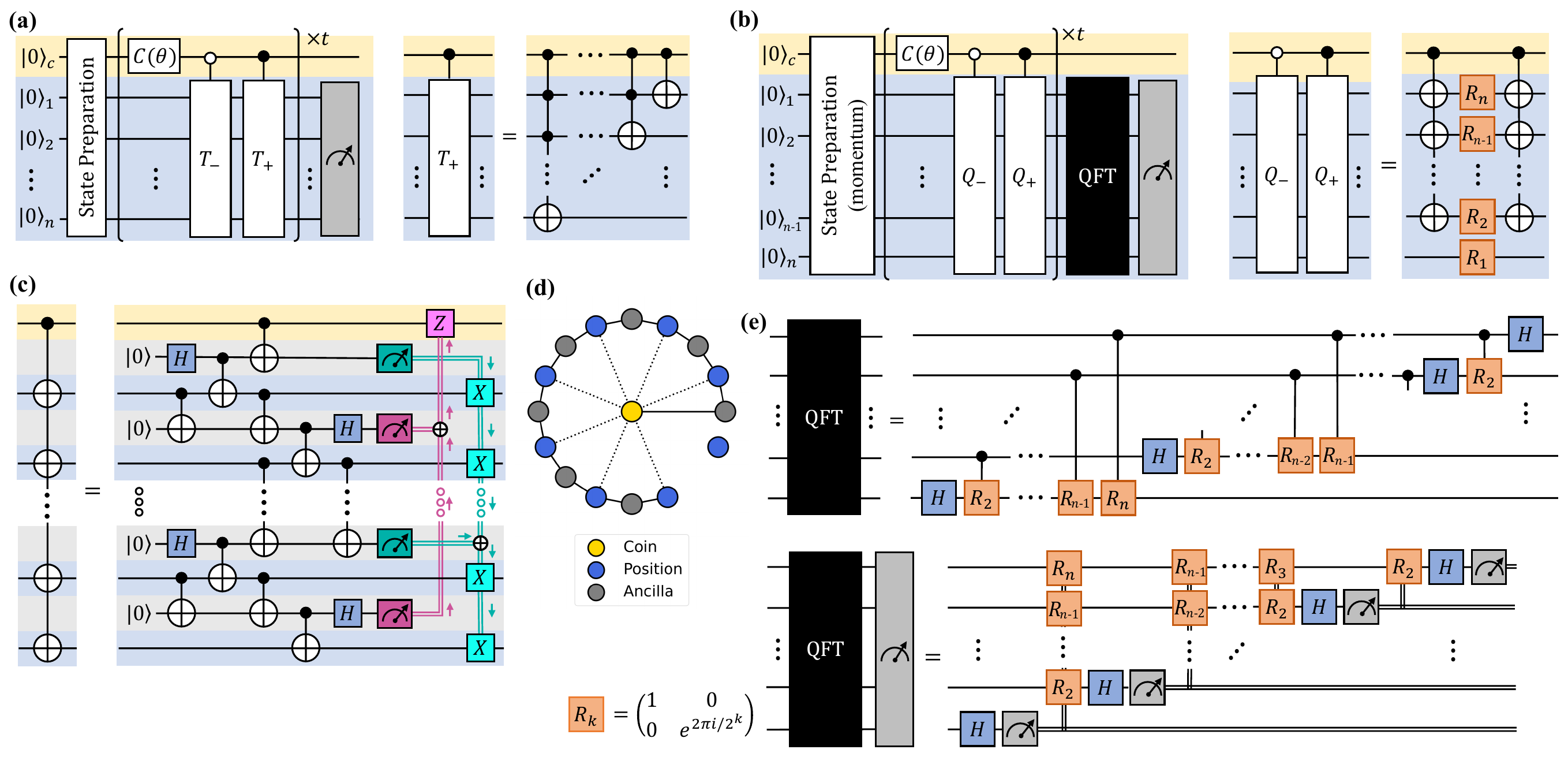}
\caption{Quantum circuits for the DTQW and the subroutines employed in its dynamic implementation. (a) The implementation in the position representation. (b) The implementation in the momentum representation. (c) Measurement-based fan-out gate.
(d) The qubit connectivity between the coin qubit and position qubits in the momentum representation. Dotted lines represent the standard fan-out star topology and solid lines represent the measurement-based 1D line topology. (e) Quantum Fourier Transform and Semiclassical Quantum Fourier Transform.}
\label{fig: quantum_circuit} 
\end{figure*}

\subsection{\label{Sec: Momentum Representation} Momentum Representation}
The representation of the time-evolution operator depends on the basis used to describe the walker, namely the position or momentum representation. These two representations are related through the Fourier transform. In this work, we consider a finite lattice with periodic boundary conditions, where the position states are encoded in binary using $n$ qubits, as illustrated in Fig.~\ref{fig: position_mapping}. 

In position representation, the matrix form of translation operators $T_{\pm}$ are:
\begin{equation}
T_+ = 
\begin{pmatrix} 
0 & 0 & 0 & \cdots & 1 \\ 
1 & 0 & 0 & \ddots & \vdots \\ 
0 & 1 & \ddots & \ddots & 0 \\ 
\vdots & \ddots & \ddots & 0 & 0 \\ 
0 & \cdots & 0 & 1 & 0 
\end{pmatrix}_{N \times N}
\label{decrementor}
\end{equation}
and
\begin{equation}
T_{-} =
\begin{pmatrix} 
0 & 1 & 0 & \cdots & 0 \\ 
0 & 0 & 1 & \ddots & \vdots \\ 
0 & 0 & \ddots & \ddots & 0 \\ 
\vdots & \ddots & \ddots & \ddots & 1 \\ 
1 & \cdots & 0 & 0 & 0 
\end{pmatrix}_{N \times N}.
\label{incrementor}
\end{equation}
where $N=2^n$ and $n$ is the number of qubits in position space.

However, in momentum representation, the translation operators can be diagonalized into phase shifts via the QFT:
\begin{equation}
    T_{\pm} = \text{QFT} \cdot {Q}_{\pm} \cdot \text{QFT}^{\dagger}
\end{equation}
where $Q_{\pm}$ are phase shift operator and satisfies $Q_-^N = Q_+^N = I$, with $Q_+ = Q_-^\dagger$. The matrix form of $Q_{\pm}$ is
\begin{equation}
Q_{\pm} = 
\begin{pmatrix}
1 & 0 & 0 & \cdots & 0 \\
0 & \omega^{\mp} & 0 & \cdots & 0 \\
0 & 0 & \omega^{\mp2} & \cdots & 0 \\
\vdots & \vdots & \vdots & \ddots & \vdots \\
0 & 0 & 0 & \cdots & \omega^{\mp(N-1)}
\end{pmatrix}_{N \times N},
\label{eq: Q}
\end{equation}
where $\omega = e^{2\pi i / N}$. Therefore, the single-step walk operator in the momentum representation is given by
\begin{equation}
    \begin{aligned}
    \tilde{U}_{\text{DTQW}} &= \tilde{S}(C(\theta) \otimes I_p) \\
    &= \tilde{S}_{+}\tilde{S}_{-}(C(\theta) \otimes I_p),
    \end{aligned}
\end{equation}
where $\tilde{S}=\tilde{S}_{+}\tilde{S}_{-}$ is the corresponding conditional shift operator. The two constituent conditional phase-shift operators are defined as
\begin{align}
    \tilde{S}_{+} &= |0\rangle\langle0|_c \otimes I_{p} + |1\rangle\langle1|_c \otimes Q_{+}, \\
    \tilde{S}_{-} &= |0\rangle\langle0|_c \otimes Q_{-} + |1\rangle\langle1|_c \otimes I_{p}.
\end{align}

\section{\label{Sec: Implementation}Quantum Circuit Implementation}

\subsection{\label{Sec: Quantum Circuit}Unitary Architecture}

In position representation, the walk is described by Eq.~\eqref{eq: DTQW_matrix} and the corresponding circuit is shown in Fig.~\ref{fig: quantum_circuit}(a). After $t$ steps, measurement on the position registers yields the position probability distribution $P(x,t)$. The conditional shift operator $S$ is implemented using the decrementor $T_{-}$ and incrementor $T_{+}$, defined in Eqs.~(\ref{decrementor}) and (\ref{incrementor}), respectively, which are composed of multi-controlled $X$ gates. This implementation requires high qubit connectivity and deep gate decomposition, resulting in a long circuit depth after compilation to real hardware.

On the other hand, in the momentum representation shown in Fig.~\ref{fig: quantum_circuit}(b), the conditional shift operator $\tilde{S}$ is realized by a fan-out gate, where a sequence of CNOT gates is controlled by only coin qubit (see Appendix~\ref{App:Circuit_Simplification} for more details). Notably, the CNOT gates entangle the coin register and all position registers except the most significant qubit. Consequently, the qubit connectivity requirement between the coin register and the position register relaxes to a star topology.

However, the most complex part of this implementation is transferred to the QFT circuit, which inherently requires all-to-all connectivity. If we can efficiently prepare the initial state directly in the momentum representation, we can realize the quantum circuit of DTQW in momentun representation efficiently.

\begin{table}[b]
\caption{Resource comparison for DTQW implementations with \(n\geq 2\) position qubits evolved over \(t\) steps on a 1D line topology. The resource requirements are divided into the evolution and terminal-readout stages. The evolution resource estimates are based on the circuit constructions described in Ref.~\cite{baumer2025quantum}.}

\label{tab:resource_scaling}
\begin{ruledtabular}
\begin{tabular}{lccc}
Resource & Unitary & Hybrid & Dynamic \\
\colrule
Number of qubits & $n + 1$ & $n + 1$ & $2n$ \\
Evolution CNOT gate depth & $(4n - 6)t$ & $(4n - 6)t$ & $10t$ \\
Evolution CNOT gate count & $(4n - 6)t$ & $(4n - 6)t$ & $(6n - 8)t$ \\
Evolution DC rounds & $0$ & $0$ & $2t$ \\
Terminal readout & QFT+M & SQFT & SQFT \\
Total DC rounds & $0$ & $n - 1$ & $2t + n - 2$ \\
\end{tabular}
\end{ruledtabular}
\end{table}

\subsection{\label{Sec: Dynamic Circuit}Dynamic Architecture}

To address the high-connectivity requirements of unitary architecture, we prepare the initial state directly in the momentum representation, replace the terminal QFT with the SQFT, and replace the standard fan-out gates used during time evolution with measurement-based fan-out gates. This dynamic architecture enables each DTQW evolution step to be implemented with constant CNOT depth on hardware with 1D qubit connectivity, while the terminal readout requires no additional qubit connectivity.

\subsubsection{\label{Sec: Fan-Out Gate}Measurement-Based Fan-out Gate}

Executing a unitary fan-out gate on hardware with limited connectivity requires additional SWAP gates, which substantially increases the circuit depth as the number of target qubits grows. To overcome this limitation, we adopt the measurement-based fan-out gate proposed in Ref.~\cite{baumer2025quantum} (see Fig.~\ref{fig: quantum_circuit}(c)), which introduces $d$ ancilla qubits to couple a single control qubit to $d$ target qubits, requiring $2d+1$ qubits in total. This construction transforms the original star connectivity between the control and target registers into a one-dimensional (1D) line topology. After the initial entanglement preparation, the ancilla qubits undergo parallel MCMs, followed by classically FF operations on the target qubits. Throughout this work, we define a DC round as a sequential layer comprising a set of parallel MCMs and their associated classically FF operations. Because all measurements and conditional operations in this protocol can be scheduled in parallel, the entire fan-out operation is completed within a single DC round.

Consider a DTQW with $n$ position qubits. Since the most significant position qubit is decoupled from the coin register and the fan-out network, only $d=n-1$ position qubits participate in the fan-out operations, as shown in Fig.~\ref{fig: quantum_circuit}(b). The corresponding connectivity between the coin qubit and the position qubits is illustrated in Fig.~\ref{fig: quantum_circuit}(d). The dotted and solid lines indicate the connectivity required by the unitary and dynamic architectures, respectively. Consequently, when $n\ge2$, the dynamic architecture additionally introduces $n-1$ ancilla qubits, bringing the total to $2n$ qubits. According to the resource analysis in Ref.~\cite{baumer2025quantum}, a unitary fan-out gate compiled onto a 1D line requires \(2d-1\) CNOT gates, whereas its measurement-based counterpart requires \(3d-1\) CNOT gates with a constant CNOT depth of five. Since each DTQW evolution step consists of two fan-out gates, the resulting CNOT gate counts are \(4n-6\) and \(6n-8\) for the unitary and dynamic implementations, respectively. The corresponding CNOT depths are \(4n-6\) and \(10\), respectively. As a trade-off, the dynamic architecture requires two DC rounds per evolution step. In Table~\ref{tab:resource_scaling}, we illustrate the evolution resource comparison between unitary and dynamic architectures in 1D line connectivity evolved over $t$ steps.

To enable ancilla reuse without dedicated reset instructions, we use measurement-conditioned feed-forward operations. Specifically, an X gate is conditionally applied to a measured ancilla when the corresponding measurement outcome is one; otherwise, no operation is applied. This procedure returns the measured ancilla to \(|0\rangle\) in the ideal case, allowing it to be reused in subsequent operations. The conditional corrections are integrated into the existing FF operations rather than being implemented through separate reset instructions.

\subsubsection{\label{Sec: SQFT}Semiclassical Quantum Fourier Transform}

The unitary implementation of the $n$-qubit QFT requires $O(n^2)$ coherent two-qubit controlled-phase gates with all-to-all connectivity between $n$ qubits. By combining the QFT and sequential measurement (QFT+M), the SQFT replaces controlled-phase gates with sequential single-qubit measurements and classically conditioned single-qubit phase gates, as illustrated in Fig.~\ref{fig: quantum_circuit}(e). Through this dynamic substitution, the resource scaling is drastically reduced from $O(n^2)$ coherent two-qubit gates in the standard unitary formulation to $O(n)$ MCMs and subsequent classical FF operations.

This dynamic circuit approach is uniquely suited for the terminal readout. When evaluating the position probability distribution of the walker, the QFT required to map the momentum representation back to the position representation can be executed entirely semiclassically. Therefore, the SQFT resolves the connectivity bottlenecks associated with executing the walk in the momentum representation.

For the terminal readout of a DTQW with \(n\) position qubits, the SQFT requires \(n-1\) sequential DC rounds, followed by a terminal measurement of the least significant position qubit. In our implementation, the most significant position qubit is decoupled from both the coin register and the fan-out network. Consequently, the first SQFT MCM layer and its associated FF operations can be scheduled in parallel with the final MCM layer of the time evolution, reducing the total number of sequential DC rounds by one. The total number of DC rounds in the dynamic architecture is therefore
\[
\begin{aligned}
\mathcal{N}_{\mathrm{DC}}^{\mathrm{Dynamic}}
&=2t+(n-1)-1\\
&=2t+n-2,
\end{aligned}
\]
where \(n\geq 2\) and \(t\geq 1\), as summarized in Table~\ref{tab:resource_scaling}. This overlap is possible because the two MCM layers have no mutual feed-forward dependencies.

\subsection{\label{Sec: Hybrid Circuit}Hybrid Architecture}

To isolate the benefit of SQFT and provide a practical implementation, we also consider a hybrid architecture that combines unitary time evolution with the SQFT for terminal readout. In this scheme, the conditional shift operators are implemented using the standard unitary circuit, while the terminal position readout is executed via the SQFT.

This hybrid approach eliminates the coherent two-qubit gate overhead and all-to-all connectivity required by the standard unitary QFT, without incurring the cumulative MCM errors associated with measurement-based fan-out gates at every time step during the evolution. In terms of resource requirements, the hybrid circuit uses only $n+1$ qubits (no ancilla qubits required) and maintains a CNOT depth of \(O(n)\) per evolution step and requires \(n-1\) sequential DC rounds only during the terminal SQFT readout (see Table~\ref{tab:resource_scaling}). Consequently, the hybrid architecture provides an intermediate approach between the unitary and dynamic architectures, balancing connectivity requirements against the measurement overhead introduced by DCs.

\subsection{\label{Sec: Initial state preparation}Initial state preparation}

For the initial state considered in this work, we initialize the walker at the origin, \(|x=0\rangle\), which corresponds to an equal superposition of all momentum eigenstates:
\[
|x=0\rangle
=
\frac{1}{\sqrt{N}}\sum_{k=0}^{N-1}|k\rangle_k.
\]
This state can be directly prepared by applying Hadamard gates to all position qubits:
\[
H^{\otimes n}|0\rangle^{\otimes n}
=
\frac{1}{\sqrt{N}}\sum_{k=0}^{N-1}|k\rangle_k.
\]
Thus, the initial state preparation requires only single-qubit gates in our implementation. We emphasize that this efficient preparation is specific to the localized initial state at the origin. For a general initial state specified in the position representation, its amplitudes in momentum representation are given by the discrete Fourier transform of the amplitudes in position representation, and preparing the corresponding state may require additional quantum circuit resources.

\section{\label{Sec: Results}Experimental Results}
To evaluate the performance of circuit architectures for DTQWs, we conduct two experimental benchmarks on \textit{ibm\_boston} (an IBM Quantum Heron processor). First, we investigate the spatial scalability of a single-step DTQW for the unitary, dynamic, and hybrid architectures, including an evaluation of reduced MCM durations. Second, we execute time evolutions to assess multi-step performance under both non-trivial quantum interference and deterministic propagation. For all experiments, we incorporate dynamical decoupling (DD) \cite{viola1999dynamical} to suppress idle-time decoherence and apply measurement error mitigation \cite{nation2021scalable} to the final readout of the position qubits.

\begin{figure}[t]
    \includegraphics[width=\linewidth]{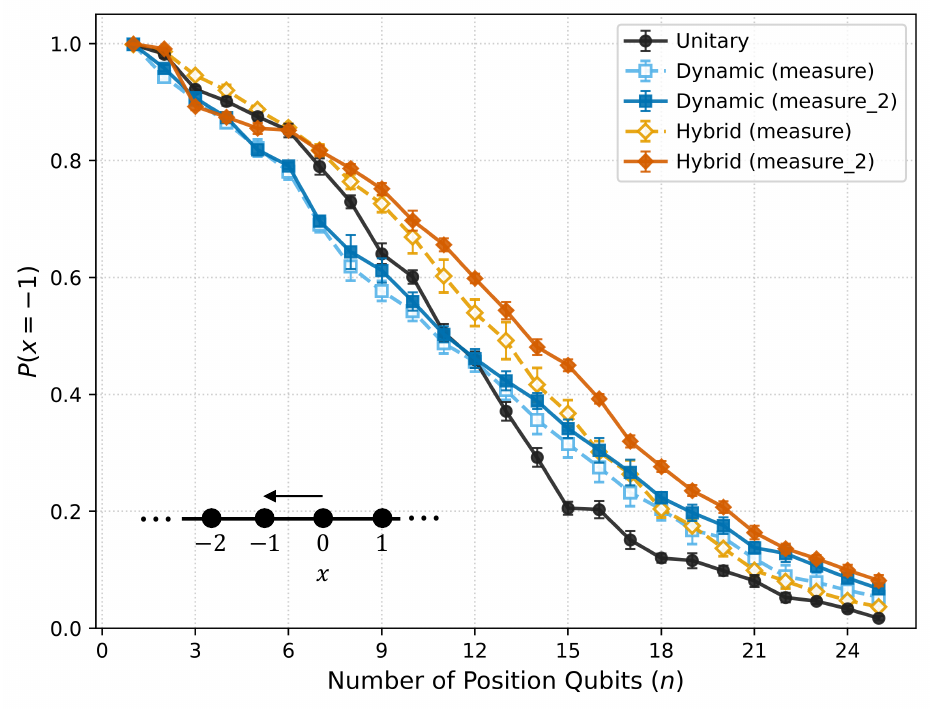}
    \caption{Single-step DTQW scalability benchmark comparing the unitary, dynamic, and hybrid circuit architectures on a 1D hardware topology. The probability $P(|x=-1\rangle)$ is plotted as a function of the number of position qubits $n$ for the left-shift benchmark (from $x=0$ to $x=-1$) as shown in the inset, where the initial state is $|\Psi(0)\rangle = |0\rangle_c\otimes|x=0\rangle$ and the coin is an identity gate. Curves labeled ``(\texttt{measure})'' and ``(\texttt{measure\_2})'' denote implementations of MCM using the standard measurement instruction (2180~ns) and the faster measurement instruction (1380~ns) on \textit{ibm\_boston}, respectively. The error bars represent one standard deviation across the 10 independent runs.}
    \label{fig: single-step_benchmark_exp}
\end{figure}

\subsection{\label{Sec: single_step}Single Step Benchmark}

To evaluate the spatial scalability of the proposed architectures (unitary, dynamic, and hybrid architectures), we implement a single-step DTQW using an identity coin as a benchmark. The system is initialized in state $|\Psi(0)\rangle = |0\rangle_c \otimes |x=0\rangle$. After one evolution step, the walker is expected to shift from \(x=0\) to \(x=-1\)

Figure~\ref{fig: single-step_benchmark_exp} compares the probability of finding the walker at the correct position $P(x=-1)$ for system sizes ranging from $n=1$ to $n=25$ position qubits. In addition to the standard \texttt{measure} duration of 2180~ns, we evaluate optimized dynamic and hybrid implementations that utilize dedicated MCM operations with a reduced duration of 1380~ns via \texttt{measure\_2}, thereby shortening idle times on spectator qubits. All circuits are compiled onto a 1D qubit chain, with implementation details provided in Appendix~\ref{App:Single-step}.

For small system sizes (\(n\leq6\)), the unitary and hybrid architectures achieve comparable performance and slightly outperform the dynamic architecture, whose performance is affected by the additional ancilla overhead and MCM noise. However, as the system size grows, the two-qubit gate overhead of the unitary QFT and the depth of the unitary fan-out gate on a 1D chain cause the unitary implementation to degrade rapidly. Consequently, the hybrid architectures surpass the unitary implementation for $n \ge 7$, while the dynamic architecture outperforms the unitary architecture for $n \ge 12$. Furthermore, reducing the measurement duration from 2180~ns to 1380~ns yields a consistent improvement in success probability for both dynamic and hybrid architectures across intermediate and large $n$.

\begin{figure*}[ht]
    \centering
    \includegraphics[width=\textwidth]{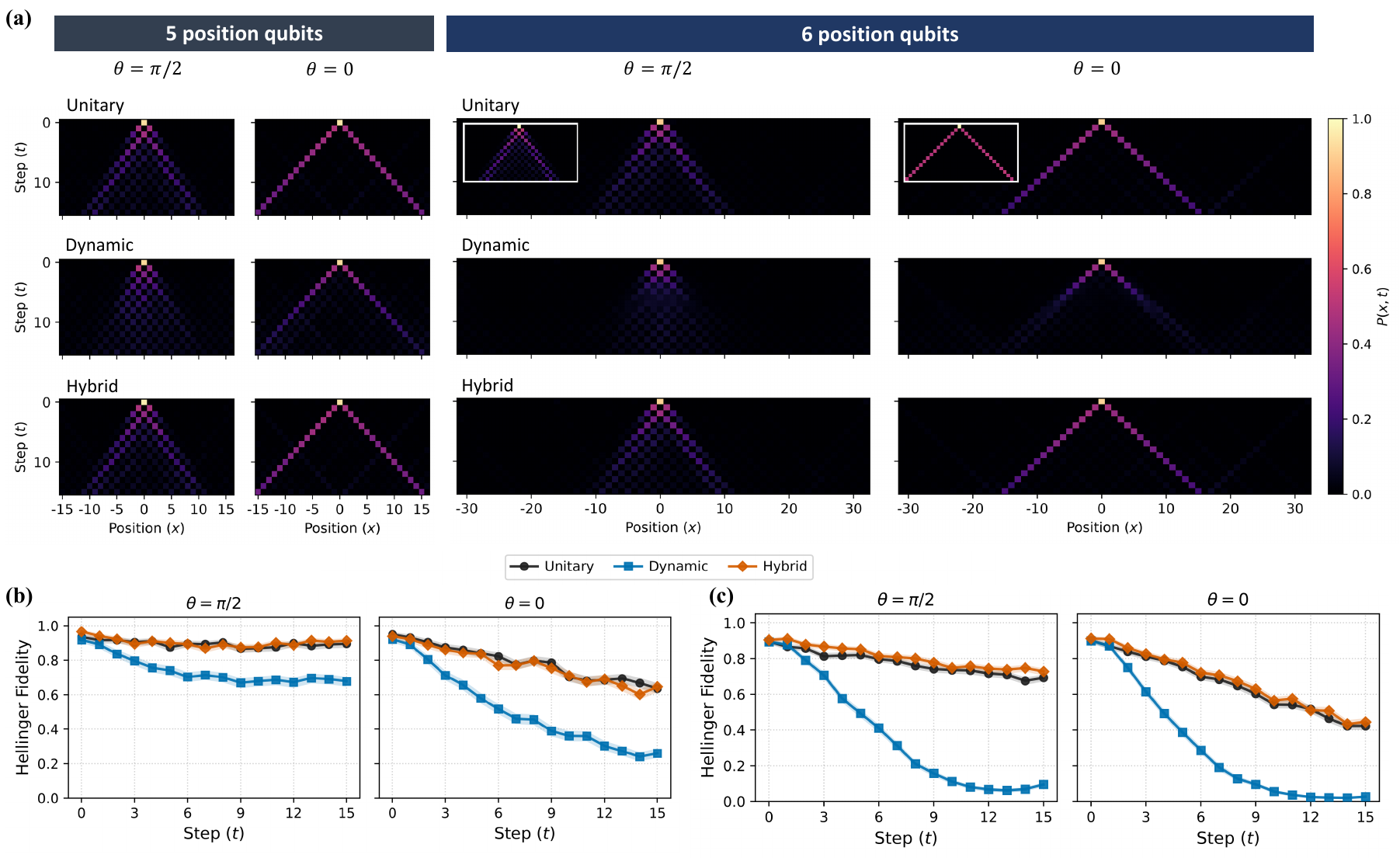}
    \caption{Experimental results of the DTQW time evolution implemented using unitary, dynamic, and hybrid circuit architectures. (a) Spacetime diagrams of the position probability distribution $P(x,t)$ for the initial state $|\Psi(0)\rangle = \frac{1}{\sqrt{2}}(|0\rangle_c+|1\rangle_c)\otimes|x=0\rangle$ on systems with five (left) and six (right) position qubits, using coin $C(\theta) = R_x(\theta)$ with $\theta=\pi/2$ and $\theta=0$. The rows correspond to the three circuit architectures, while the columns distinguish the system sizes and coin rotation angles. (b, c) Hellinger fidelity as a function of the evolution step $t$ for (b) five and (c) six position qubits. Error bars represent 95\% bootstrap confidence intervals estimated from 2,000 bootstrap resamples.}
    \label{fig: spacetime_evolution}
\end{figure*}

\subsection{\label{Sec: multi_step}Multi-Step Time Evolution}

To investigate the trade-off between circuit depth and cumulative MCM errors over extended evolutions, we execute 15-step DTQWs on systems with \(n=5\) and \(n=6\) position qubits, using the coin \(C(\theta)=R_x(\theta)\) and comparing the unitary, dynamic, and hybrid architectures. For the dynamic and hybrid implementations, we use the optimized \texttt{measure\_2} instruction to reduce MCM duration. The walker is initialized in the state $|\Psi(0)\rangle = \frac{1}{\sqrt{2}}(|0\rangle_c + |1\rangle_c) \otimes |x=0\rangle$. We consider two coin rotation settings: a non-trivial quantum walk ($\theta = \pi/2$), where coin state coupling induces path interference, and a deterministic walk ($\theta = 0$), where the walker propagates strictly along the light cone. The experimental details can be found in Appendix~\ref{App:Multi-step}.

Figure~\ref{fig: spacetime_evolution}(a) presents the experimental spacetime diagrams of the position probability distribution $P(x,t)$, with the ideal distributions shown in the insets. To quantify the performance, we compute the fidelity between the experimental distribution $P(x,t)$ and the ideal distribution $Q(x,t)$ using the Hellinger fidelity,
\begin{equation}
    F(P, Q) = (\sum_x \sqrt{P(x,t) Q(x,t)})^2,
\end{equation}
plotted as a function of time step $t$ in Figs.~\ref{fig: spacetime_evolution}(b) and \ref{fig: spacetime_evolution}(c) for $n = 5$ and $n = 6$, respectively. 

Across both system sizes and coin angles, the hybrid architecture closely matches the unitary architecture throughout the entire 15-step evolution, confirming that substituting the terminal QFT with the SQFT eliminates all-to-all connectivity overhead without sacrificing multi-step fidelity. Conversely, the dynamic architecture exhibits a steeper fidelity decay with \(t\), as each time step introduces two DC rounds. The cumulative measurement latency and readout errors contribute significantly to the degradation of the measured distributions. Together with the single-step benchmark, these results highlight a clear hardware-dictated trade-off between spatial scalability and temporal scalability.

\section{\label{Sec: Conclusions}Conclusions}

In this study, we demonstrated the potential of DCs for improving the spatial scalability of DTQW implementations on an IBM Quantum Heron processor (\texttt{ibm\_boston}) by comparing unitary, hybrid, and dynamic architectures mapped onto a 1D line topology. By combining measurement-based fan-out gates with the SQFT, our approach eliminates the all-to-all connectivity overhead of the standard QFT and reduces the single-step CNOT gate depth of the walk operator to a constant $O(1)$, overcoming the $O(n)$ depth scaling and SWAP gate overhead of unitary implementations on limited-connectivity devices.

Our experimental benchmarks evaluate scalability across both system size ($n$) and evolution time ($t$). In the single-step position scalability benchmark, the hybrid and dynamic architectures achieve higher single-step success probabilities than the unitary implementation for system sizes \(n\geq7\) and \(n\geq12\), respectively. Moreover, reducing the MCM duration from 2180~ns (\texttt{measure}) to 1380~ns (\texttt{measure\_2}) noticeably improves success probabilities, demonstrating that readout duration directly impacts DC performance through the interplay between spectator-qubit idle times and device coherence times. Conversely, for 15-step evolutions with both nontrivial quantum interference ($\theta = \pi/2$) and deterministic propagation ($\theta = 0$), the hybrid architecture closely matches the fidelity of the unitary architecture throughout the evolution for $n=5$ and outperforms it for $n=6$. In contrast, the fidelity of the dynamic architecture degrades more rapidly with increasing evolution time $t$. Across both benchmarks, in addition to readout duration, the calibrated measurement error rates on \texttt{ibm\_boston} remain substantially higher than two-qubit CZ gate errors, which limits the achievable fidelity of hybrid and dynamic architectures.

These findings establish practical architectural guidelines for near-term quantum simulations. While the hybrid architecture offers a balance between reduced connectivity overhead and high multi-step fidelity under the tested conditions, the dynamic architecture provides a scalable pathway for large-qubit systems. Continued improvements in DC speed and fidelity could extend the practical advantages of DCs to deeper, multi-step DTQW.

\begin{acknowledgments}
W.T.W. and C.R.C. acknowledge funding from the National Science and Technology Council under Grant No. NSTC 113-2112-M-033-011 (Taiwan). This work is also supported in part by National Taiwan University. We are grateful to the NTU-IBM Quantum Hub for providing access to quantum computing resources and hardware usage allocations. We also thank Nate Earnest-Noble at IBM for helpful technical advice on dynamic circuits and dynamical decoupling.
\end{acknowledgments}

\bibliography{apssamp}% Produces the bibliography via BibTeX.

\clearpage
\onecolumngrid

\appendix

\section{\label{App:Circuit_Simplification}Circuit Simplification}

\begin{figure*}[h]
    \centering
    \includegraphics[width=0.7\linewidth]{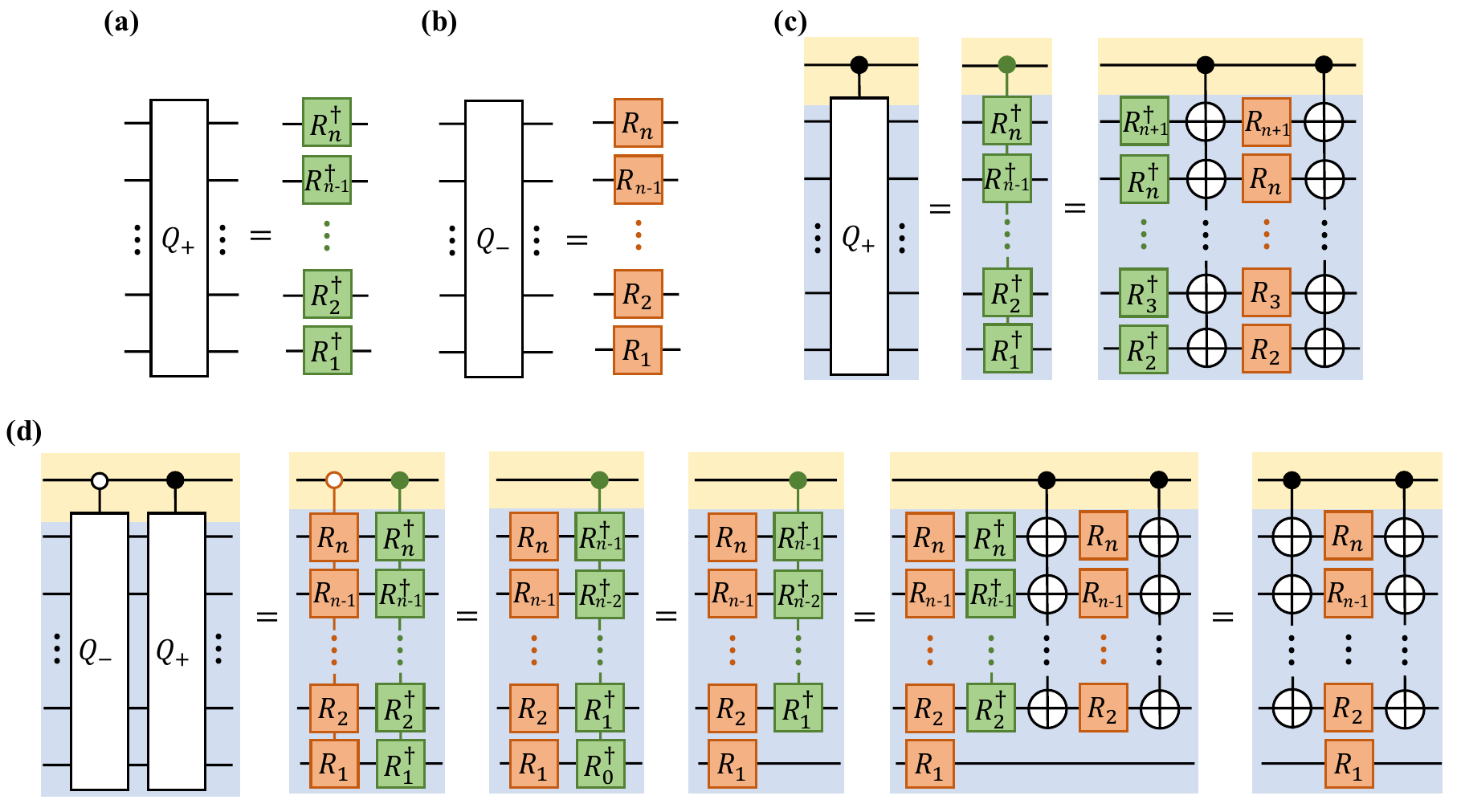}
    \caption{Circuit simplification for $\tilde{S}$. (a, b) Quantum circuits for $Q_{+}$ and $Q_{-}$, respectively, which are realized by single-qubit phase gates acting on the position registers. (c) Decomposition of $\tilde{S}_{+}$ into parallel controlled-phase gates, requiring two fan-out gates. (d) Derivation of the circuit simplification for $\tilde{S}$.}
    \label{fig:circuit_simplification}
\end{figure*}

In Fig.~\ref{fig: quantum_circuit}(b), we show the quantum circuit of DTQW. The circuits for $Q_{+}$ and $Q_{-}$ are shown in Figs.~\ref{fig:circuit_simplification}(a) and \ref{fig:circuit_simplification}(b), respectively, and are realized by single-qubit phase gates acting on the position registers. Consequently, $\tilde{S}_{-}$ and $\tilde{S}_{+}$ are realized by parallel controlled-phase gates, which are further implemented using single-qubit phase gates and two fan-out gates. Figure~\ref{App:Circuit_Simplification}(b) illustrates the decomposition of $\tilde{S}_{+}$ as an example.

When $\tilde{S}_{-}$ and $\tilde{S}_{+}$ are applied sequentially, the circuit of $\tilde{S}$ can be simplified so that only two fan-out gates are needed in total. The derivation is shown in Fig.~\ref{fig:circuit_simplification}(d). In addition, the most significant position qubit becomes decoupled from the coin register and the other position registers, thereby relaxing the overall qubit connectivity requirements.

\section{\label{App:Experimental_details}Experimental Details}

All experiments were executed on the IBM Quantum Heron processor \texttt{ibm\_boston}. On this device, the operation durations are 68~ns for a CZ gate, 2180~ns for the \texttt{measure} instruction, 1380~ns for the \texttt{measure\_2} instruction, and approximately 552~ns for the classical FF operation. We employed the \texttt{XpXm} DD sequence to mitigate decoherence during circuit execution. Below, we summarize the qubit layouts, calibration data, and scheduled circuit durations. 

\subsection{\label{App:Single-step}Single-Step Benchmark}

\begin{figure*}[b]
    \centering
    \includegraphics[width=\linewidth]{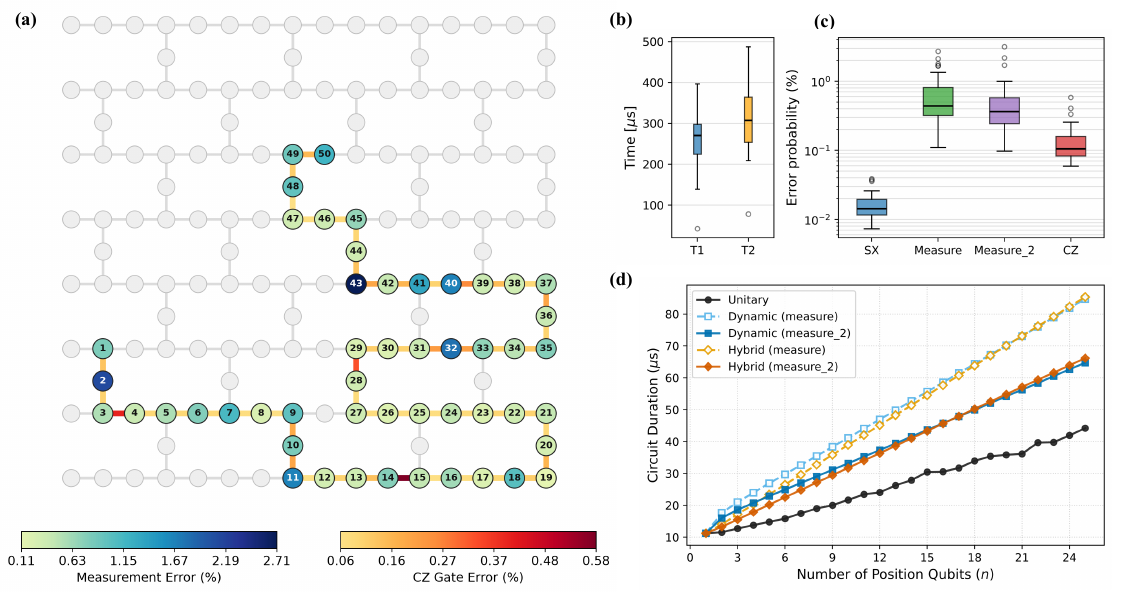}
    \caption{Hardware calibration data and circuit durations for the single-step spatial scalability benchmark on \texttt{ibm\_boston}. (a) The 50-qubit 1D chain mapped onto the heavy-hex topology, where node colors indicate calibrated measurement error probabilities and edge colors indicate CZ gate error probabilities. (b) Box plots of the $T_1$ and $T_2$ coherence times across the chain. (c) Corresponding error probability distributions for the SX gate, measure, measure\_2 and CZ gate. (d) Scheduled circuit duration as a function of the number of position qubits for the unitary, dynamic, and hybrid architectures using both \texttt{measure} and \texttt{measure\_2}.}
    \label{fig:single_step_details}
\end{figure*}

Figure~\ref{fig:single_step_details} illustrates the calibration data and circuit execution times for the single-step scalability benchmark. A 50-qubit chain is selected on the heavy-hex topology of the IBM Heron processor, as shown in Fig.~\ref{fig:single_step_details}(a), with node and edge colors indicating the calibrated measurement and CZ gate error probabilities, respectively. The distributions of $T_1$ and $T_2$ coherence times and gate/measurement error probabilities across this chain are shown in Figs.~\ref{fig:single_step_details}(b) and \ref{fig:single_step_details}(c).

Figure~\ref{fig:single_step_details}(d) compares the scheduled circuit durations across all five implementations. Despite its $O(n^2)$ two-qubit gate overhead, the unitary circuit exhibits the shortest overall execution time due to the much shorter duration of CZ gates compared to MCMs. Furthermore, replacing \texttt{measure} with \texttt{measure\_2} reduces the total circuit duration for both the dynamic and hybrid architectures. Each circuit was executed with 2048 shots per run, and the experiment was repeated 10 times.

\subsection{\label{App:Multi-step}Multi-Step Time Evolution}

\begin{figure*}[b]
    \centering
    \includegraphics[width=0.85\linewidth]{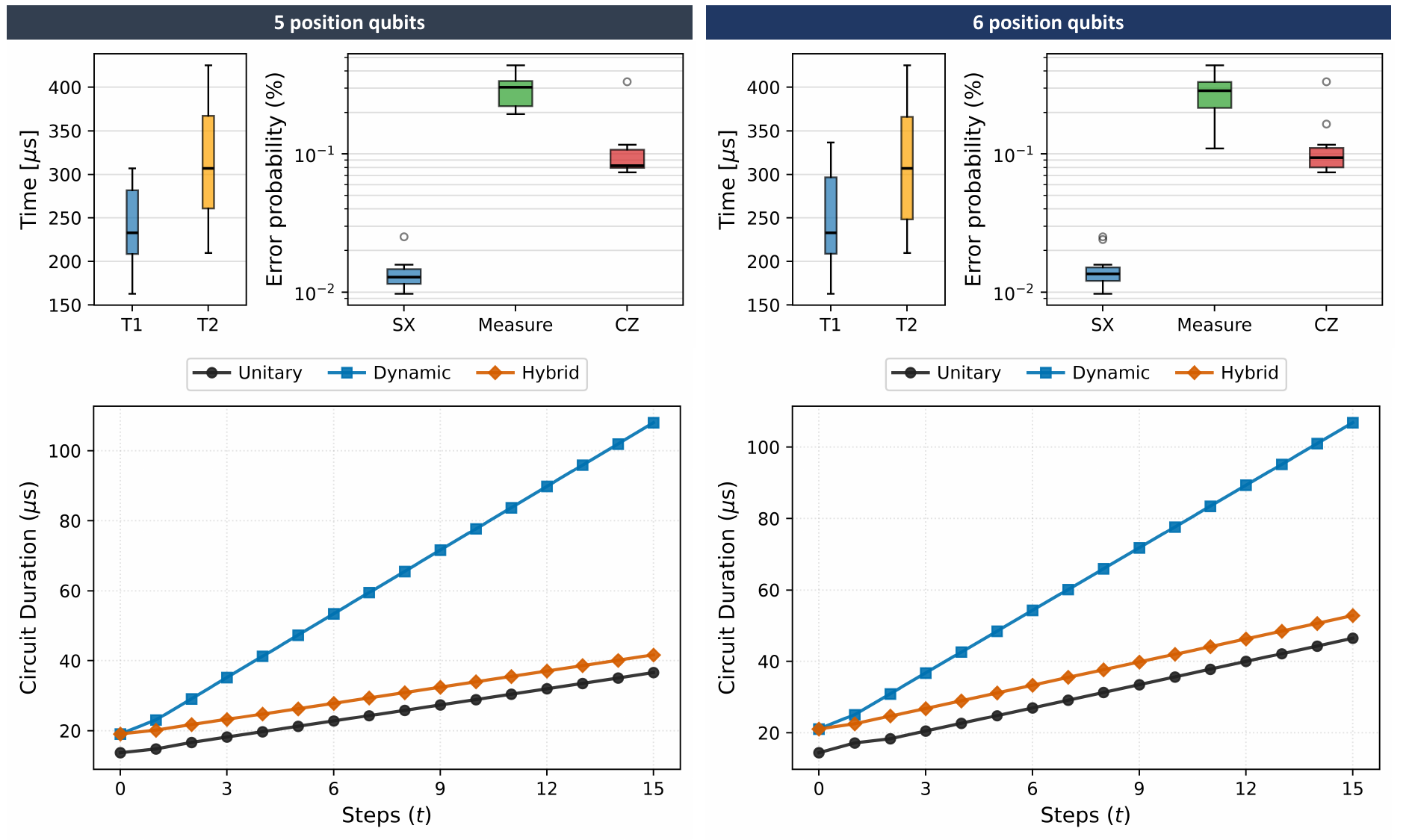}
    \caption{Hardware calibration data and circuit durations for the time evolution experiments on \texttt{ibm\_boston} for $n = 5$ (left) and $n = 6$ (right) position qubits. (Top) Box plots of the $T_1$ and $T_2$ coherence times alongside the error distributions for the SX gate, measure, and CZ gate on the utilized qubit chain. (Bottom) Scheduled circuit duration as a function of time step comparing the unitary, dynamic, and hybrid implementations.}
    \label{fig:time_evolution_details}
\end{figure*}

Figure~\ref{fig:time_evolution_details} presents the corresponding calibration data and scheduled circuit durations for time evolution experiments on systems with $n = 5$ (left) and $n = 6$ (right) position qubits, where the dynamic and hybrid architectures utilize the \texttt{measure\_2} instruction.

For both system sizes, the duration difference between the hybrid and unitary architectures is only a small constant offset arising from the terminal SQFT readout. In contrast, since the two-qubit gate depth per time step remains constant in the dynamic architecture, its total execution time is nearly independent of the system size, resulting in similar durations for $n=5$ and $n=6$. However, the two DC rounds required at each time step substantially increase the overall circuit duration. Each circuit was executed with 1024 shots for $n=5$ and 2048 shots for $n=6$.

\end{document}